\documentclass[aps,prl,twocolumn,groupedaddress]{revtex4-2}
\usepackage{amsmath}
\usepackage{amssymb}
\usepackage{graphicx}
\usepackage{bm}
\usepackage{braket}
\usepackage{mathrsfs}

\begin{document}

\title{Quantum Particle in Classical Field Theory}

\author{Christof Wetterich}
\affiliation{Institut f\"ur Theoretische Physik\\
    Universit\"at Heidelberg\\
    Philosophenweg 16, D-69120 Heidelberg}

\begin{abstract}
Particles are not the fundamental entities of nature. They rather are
probabilistic objects in a field theory corresponding to excitations of a
probabilistic vacuum. We demonstrate this numerically for classical
fields in a potential. A particular subsystem of one-particle probability
distributions is parameterized by a complex wave function. The evolution
of the probability distribution according to the classical Liouville
equation maps precisely to the evolution of the complex wave function
according to the quantum Schr\"odinger equation. This classical
probabilistic description of a quantum particle holds for an arbitrary
potential.
\end{abstract}

\maketitle

\emph{Introduction.} -- Historically, atoms and later elementary particles
have been considered as the fundamental constituents of nature. Quantum
field theory has shifted this view. Protons are complicated excitations of
a complex vacuum. The properties of particles depend on the vacuum -- the
mass of the electron is given by the expectation value of the Higgs field.
The fundamental entities are fields rather than particles. We pursue here
the hypothesis that a probabilistic classical field theory can describe
quantum particles. In Ref.~\cite{CWDS} it has been advocated that a
classical field theory for a complex scalar field in the presence of an
external (background) potential can describe a quantum particle in this
potential. This Letter investigates this claim numerically. In particular,
we describe quantum tunnelling in 1+1 dimensions.

There are other interesting approaches attempting to describe a quantum
particle by classical physics. This includes cellular automata
\cite{THOOFT}, stochastic mechanics \cite{NELSON}, prequantum statistical
field theory \cite{KHRENNIKOV}, Bohm trajectories \cite{BOHM}, or the
Husimi function in quantum optics \cite{HUSIMI}. Our approach may convince
by its simplicity and close connection to quantum field theory. Quantum
field theory is a subsystem of the probabilistic classical field
theory \cite{CWDS}.

\begin{figure}
  \centering
  \includegraphics[width=\columnwidth]{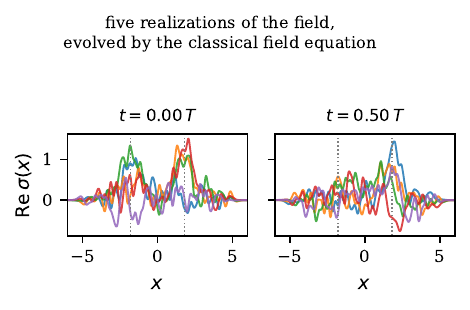}
  \caption{For five individual classical realizations, we plot
  $\mathrm{Re}\,\sigma(x,t)$ at $t=0$ (left) and evolved thereafter purely
  classically, Eq.~\eqref{eq:fieldeq}, to $t=T/2$ (right). Dotted lines
  mark the well centres $x=\pm a$ of the potential. No single
  realization resembles a localized particle.}
  \label{fig:1}
\end{figure}

\emph{The classical field equation.} -- Consider a classical complex
scalar field $\sigma(t,x)$ obeying the linear
field equation
\begin{equation}
  \partial_t^2\sigma = -B\,\sigma ,\qquad B=H_S^2 ,
  \label{eq:fieldeq}
\end{equation}
where $H_S$ is a positive Hermitian operator. For a non-relativistic
particle in a potential $V(x)$ we take
$H_S=-\partial_x^2/2M+V(x)$.
Without influence on the following one can shift $B$ by a constant, say
$M^2$. The field equation~\eqref{eq:fieldeq} is then the non-relativistic
approximation to the relativistic Klein-Gordon equation for a complex
scalar field in an external potential.
Written for the pair $z=(\sigma(x),\pi(x))$, $\pi(x)=\partial_t\sigma(x)$,
Eq.~\eqref{eq:fieldeq} is a
deterministic first-order flow, $\dot\sigma=\pi$, $\dot\pi=-B\sigma$. Any
initial field configuration $z(0)$ is propagated to $z(t)$ by
Eq.~\eqref{eq:fieldeq}, deterministically. As a concrete example
throughout this Letter we use a standard tunnelling model, a quartic
double well $V(x)=h\big((x/a)^2-1\big)^2$
with $h=3.0$, $a=1.8$, $M=1$. Figure~\ref{fig:1} shows the time evolution
for five field configurations, or realizations. For the time unit, we
take $T=153.5$, to be motivated later.

\emph{Activity at position x.} -- We next introduce a measure for the
activity at position $x$. It associates to each field configuration $z$ a
real number $D_x(z)$. Averaged over many realizations, it will give the
probability to find a particle at $x$. From $\sigma,\pi$, we build the
complex function
\begin{equation}
  \Sigma(t,x) \equiv \big(H_S^{1/2}\sigma\big)(t,x) + i\,\big(H_S^{-1/2}\pi\big)(t,x) ,
  \label{eq:Sigma}
\end{equation}
constructed directly from the fields $\sigma,\pi$ by the operator $H_S$ of
Eq.~\eqref{eq:fieldeq} and its (spectrally defined) square root.
Next, we choose a real, normalized reference profile (a ``detector
window'' of width $w_{\rm det}=0.25$ centred at $x$),
\begin{equation}
  g_x(x') = \big(\pi w_{\rm det}^2\big)^{-1/4}
  \exp\!\left(-\frac{(x'-x)^2}{2w_{\rm det}^2}\right) ,
  \label{eq:gx}
\end{equation}
normalized so that $\int g_x(x')^2\,dx'=1$. We define
\begin{equation}
  \alpha_x(z) \equiv \int g_x(x')\,\Sigma(t,x')\,dx' ,
  \label{eq:alphax}
\end{equation}
a single complex number for every given realization $z$ and time $t$, for
each $x$. The quantity
\begin{equation}
  D_x(z) = |\alpha_x(z)|^2-\tfrac12
  \label{eq:Dx}
\end{equation}
is likewise a real number for every given realization and time --
a quantity which we can measure at every time $t$.

\begin{figure*}
  \centering
  \includegraphics[width=\textwidth]{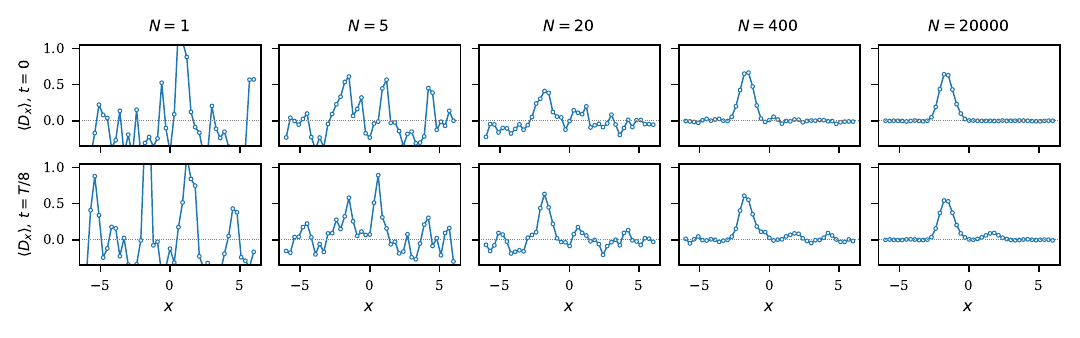}
  \caption{The ensemble average $\langle D_x\rangle$, for a growing
  number of realizations $N$ at $t=0$
  (top row) and $t=T/8$ (bottom row). A smooth curve emerges only once
  enough realizations have accumulated.}
  \label{fig:2}
\end{figure*}

Consider $N$ realizations of the field, sampled at $t=0$ from a suitable
initial ensemble (constructed in detail below) and evolved purely by
Eq.~\eqref{eq:fieldeq}. Figure~\ref{fig:2} shows the resulting ensemble average
$\langle D_x\rangle$ as $N$ grows -- $N=1,5,20,400,2\times10^4$
(columns), at $t=0$ and $t=T/8$ (rows). A single
realization ($N=1$) amounts to $\langle D_x\rangle=D_x$ for that one
realization, yielding essentially random fluctuations. The figures for
$N=5,20$ are still visibly noisy. Only once many realizations accumulate
does a smooth curve emerge. For
$N\to\infty$, the expectation value $\langle D_x\rangle$ becomes a
smooth positive probability distribution. The particle's position
probability is not a property of any single realization, but a
statistical quantity.

\emph{Classical Liouville equation.} -- Let $w(t;\sigma,\pi)$ be a probability distribution over the field
configurations $z=(\sigma,\pi)$. Since Eq.~\eqref{eq:fieldeq} is a
deterministic first-order
flow on this phase space, $w$ is simply carried along by it: it obeys the
classical Liouville equation
\begin{equation}
  \partial_t w + \dot\sigma\!\cdot\!\partial_\sigma w+\dot\pi\!\cdot\!\partial_\pi w
  + \text{c.c.} = 0 .
  \label{eq:liouville}
\end{equation}
Here $\dot\sigma=\pi$ and $\dot\pi=-B\sigma$. Equation~\eqref{eq:liouville} says that the weight $w(0;z)$
assigned to a given initial field configuration $z$ never changes along
the deterministic trajectory $z(t)$ generated by Eq.~\eqref{eq:fieldeq}. A
single realization, once drawn from the initial distribution, therefore
needs to be evolved only by Eq.~\eqref{eq:fieldeq} itself.

\emph{One-particle distribution.} -- The initial probability distribution
from which we sample representations at $t=0$ is not arbitrary. It is the
one-particle probability distribution~\cite{CWDS},
\begin{equation}
  w^{(1)}[\psi_S] = \big(2|\alpha[\psi_S]|^2-1\big)^2\,w^{(0)} ,
  \label{eq:w1}
\end{equation}
built
from two pieces, explained in turn. First, for any normalized, complex
wave function $\psi_S(x)$, $\int|\psi_S(x)|^2\,dx=1$, we define
\begin{equation}
  \alpha[\psi_S](z) \equiv \int \psi_S^*(x)\,\Sigma(t,x)\,dx .
  \label{eq:alphapsi}
\end{equation}
Second,
$w^{(0)}$ is the Gaussian ``vacuum'' probability distribution, given explicitly by
\begin{equation}
  w^{(0)}[\sigma,\pi] = \mathcal N \exp\Big(-4\langle\sigma|H_S|\sigma\rangle
  -4\langle\pi|H_S^{-1}|\pi\rangle\Big) ,
  \label{eq:w0}
\end{equation}
with $\langle\sigma|H_S|\sigma\rangle\equiv\int dx\,\sigma^*(x)(H_S\sigma)(x)$
and likewise for $\pi$. The central assertion of Ref.~\cite{CWDS} states
that the evolution of the probability distribution $w^{(1)}$ according to the
classical Liouville equation, Eq.~\eqref{eq:liouville}, corresponds
precisely to the quantum evolution of $\psi_S$ according to the
Schr\"odinger equation, $i\partial_t\psi_S=H_S\psi_S$. We will show below
that for $N\to\infty$ the expectation value $\langle D_x\rangle$ measures,
for $w^{(1)}$, the product $\psi_S^*(x)\psi_S(x)$. This can be used in
order to verify the claim numerically.

\begin{figure*}
  \centering
  \includegraphics[width=\textwidth]{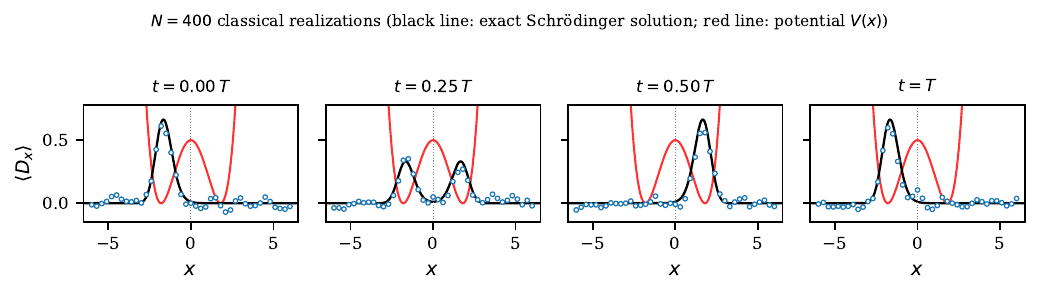}
  \caption{Ensemble average $\langle D_x\rangle$, estimated from $N=400$
  classical field realizations (open circles), sampled once from the
  one-particle distribution, Eq.~\eqref{eq:w1} for $\psi_S=\psi_L$, and
  evolved thereafter purely
  classically. This is compared with the exact Schr\"odinger density
  $|\psi_S(x,t)|^2$ (black line) at four times, $t=0,T/4,T/2,T$, spanning
  a full tunnelling period. The potential $V(x)$ is shown for orientation
  (red line). The near-exact match between the $t=0$ and $t=T$ panels
  exhibits the periodicity directly. For $N=20{,}000$, the difference
  between the sampled distribution and the exact solution of the
  Schr\"odinger equation is no longer visible on this scale.}
  \label{fig:3}
\end{figure*}

\emph{Tunnelling oscillation.} -- The parameters of the double well
introduced above are chosen so that,
for the quantum particle, the ground doublet, $E_0=1.2484$ and $E_1=1.2894$, is well
separated from the next pair (gap $\approx1.8$) and genuinely tunnels,
with period $T=2\pi/(E_1-E_0)\simeq153.5$ -- the value anticipated above.
At $t=0$ the initial wave function $\psi_L=(\varphi_0+\varphi_1)/\sqrt2$
then has $99.7\%$ of its weight in
the left well. At $t=0$ we use this Schr\"odinger wave function in order
to construct the initial one-particle distribution $w^{(1)}[\psi_L]$,
Eq.~\eqref{eq:w1}, from which we sample all the realizations used for
Figs.~\ref{fig:1}--\ref{fig:3}.

Figure~\ref{fig:3} shows the ensemble average $\langle D_x\rangle$ for
$N=400$ realizations, evolved purely by Eq.~\eqref{eq:fieldeq} --
with no further input after $t=0$. We compare this with the exact solution of
the Schr\"odinger equation, $|\psi_S(x,t)|^2$ (black line), averaged with
the same detector window, at four times
covering a full tunnelling period. Even this modest, visibly noisy
ensemble already traces the particle moving from the left well into the
right well and back. The near match between the $t=T$ and $t=0$ panels
shows the periodicity directly. This is far from obvious, since the classical
evolution \eqref{eq:fieldeq} was never told about the gap $E_1-E_0$
setting this period. The periodicity is a property of the probability
distribution. Individual realizations do not show it.

\emph{The exact theorem.} -- The theorem that $w^{(1)}[\psi_S]$ keeps
its form under the evolution according to the Liouville equation, with
$\psi_S$ following the Schr\"odinger equation, has been proven in
Ref.~\cite{CWDS} in the context of a quantum field theory embedded in
the probabilistic classical field theory. We provide here a simple
proof adapted to our purpose.
Expanding in the eigenbasis $H_S\varphi_n=\omega_n\varphi_n$,
$\sigma(t,x)=\sum_n\sigma_n(t)\varphi_n(x)$, Eq.~\eqref{eq:fieldeq} becomes,
for each complex mode coefficient $\sigma_n(t)$, the ordinary classical oscillator
equation $\ddot\sigma_n=-\omega_n^2\sigma_n$. This amounts to a pure harmonic rotation,
\begin{equation}
  a_n(t)\equiv\sqrt{\omega_n}\,\sigma_n(t)+\frac{i\,\pi_n(t)}{\sqrt{\omega_n}}\ ,\qquad
  a_n(t)=a_n(0)\,e^{-i\omega_n t} .
  \label{eq:modeevol}
\end{equation}
We also expand $\psi_S$ in this basis, $\psi_S(t,x)=\sum_n\psi_{S,n}(t)\varphi_n(x)$. If
$\psi_S$ obeys the Schr\"odinger equation in quantum mechanics, one has
$\psi_{S,n}(t)=e^{-i\omega_n t}\psi_{S,n}(0)$. Inserting these expansions
yields $\alpha[\psi_S](z)=\sum_n\psi_{S,n}^*a_n(z)$. For every single
realization $z=(\sigma,\pi)$, one finds
\begin{equation}
  \alpha\big[\psi_S(t)\big]\big(z(t)\big)=\alpha\big[\psi_S(0)\big]\big(z(0)\big) ,
  \label{eq:theorem}
\end{equation}
where $z(t)$ is obtained from $z(0)$ by the purely classical rotation
\eqref{eq:modeevol} and $\psi_S(t)$ from $\psi_S(0)$ by the purely quantum
Schr\"odinger evolution -- two logically independent evolutions that agree
identically. Indeed, mode by mode, $a_n(t)=a_n(0)e^{-i\omega_nt}$ and
$\psi_{S,n}^*(t)=\psi_{S,n}^*(0)e^{i\omega_nt}$ rotate at exactly opposite
phases, so in the product $\psi_{S,n}^*(t)a_n(t)$ the two phases cancel
mode by mode. Summing over $n$ gives Eq.~\eqref{eq:theorem}.

In consequence, if $w^{(1)}$ is given by
Eq.~\eqref{eq:w1} at $t=0$, it keeps the same form for every $t$, with
$\psi_S(t)$ evolving according to the Schr\"odinger equation of a
quantum particle in the potential $V$. If the realizations $z$ sample,
in the limit $N\to\infty$, the one-particle probability distribution
$w^{(1)}$ at $t=0$, they are bound to sample $w^{(1)}$ at every later
time, with $\psi_S(t)$ a solution of the Schr\"odinger equation.
Furthermore, if the expectation value $\langle D_x\rangle$, evaluated
with $w^{(1)}$, becomes for $N\to\infty$ the product
$\psi_S^*(x)\psi_S(x)$, this holds for all $t$. Then
$\langle D_x\rangle$ is predicted to evolve according to the quantum
Schr\"odinger equation.

\emph{Observables from classical realizations.} -- We want to show that
\begin{equation}
  \big\langle D_x\big\rangle_{w^{(1)}[\psi_S]} = |\psi_S(x)|^2 ,
  \label{eq:formula}
\end{equation}
coarse-grained over the window $w_{\rm det}$. With $\alpha_x\equiv\alpha[g_x]$
we have to prove
\begin{equation}
  4\int D\sigma D\pi\,\Big(|\alpha_x|^2-\tfrac12\Big)\Big(|\alpha[\psi_S]|^2-\tfrac12\Big)\,w^{(0)}
  = \big|\langle g_x|\psi_S\rangle\big|^2 .
  \label{eq:wickclaim}
\end{equation}
Both $\alpha_x$ and $\alpha[\psi_S]$ are linear functionals of the Gaussian
field $(\sigma,\pi)$ distributed according to $w^{(0)}$. They are
therefore themselves jointly circular complex Gaussian variables under
$w^{(0)}$. Their only nonzero second
moment is the cross-covariance $\langle\alpha_x^*\,\alpha[\psi_S]\rangle_{w^{(0)}}$,
equal to the overlap $\langle g_x|\psi_S\rangle$. Wick's theorem expresses
the quartic average on the left as a sum of products of this single
covariance, since circularity makes every contraction of the form
$\langle\alpha\alpha\rangle$ vanish. Resumming these contractions gives
directly the right-hand side.

Equation~\eqref{eq:formula} is exactly the quantum
position probability density already illustrated, without proof, in
Figs.~\ref{fig:2} and~\ref{fig:3} above. It turns $D_x$ into a genuine,
non-circular Monte Carlo estimator, converging as $1/\sqrt N$ exactly as
repeated individual detector clicks build up the Born-rule probability in
an experiment. Figures~\ref{fig:2}
and~\ref{fig:3} are the central result of this Letter: an ensemble of
classical field configurations, evolved by nothing but the deterministic
classical field equation \eqref{eq:fieldeq}, reproduces the quantum tunnelling density
$|\psi_S(x,t)|^2$.

\emph{Statistical observables.} -- Statistical observables involve
properties of the probability distribution, in contrast to classical
observables, which are pure functions (functionals) of the classical
fields. Typically, they involve concepts as the ``roughness'' of the
probabilistic information, expressed by quantities involving derivatives
with respect to the fields. A convenient quantity for computing
expectation values of statistical observables is the real classical
wave function $q(t,\sigma,\pi)$, which is the square root of the
probability distribution, $w(t,\sigma,\pi)=q^2(t,\sigma,\pi)$
\cite{CWQP1,CWPW}. Expectation values are computed by associating
the observable with an operator $\hat A$.
\begin{equation}
  \langle A\rangle = \int D\sigma D\pi\, q(\sigma,\pi)\,\hat A\,q(\sigma,\pi) ,
  \label{eq:expectation}
\end{equation}
where $\hat A$ can involve derivatives with respect to the fields.

The
statistical observable for the local particle number is given by
$\hat n(x)=a^\dagger(x)a(x)$, with annihilation and creation operators
involving derivatives with respect to the fields,
\begin{equation}
  a(x) \equiv \frac{1}{\sqrt2}\bigg[\Sigma(x) + \tfrac12\, H_S^{-1/2}\frac{\partial}{\partial\sigma^*(x)}
  + \tfrac{i}{2}\, H_S^{1/2}\frac{\partial}{\partial\pi^*(x)}\bigg] .
  \label{eq:ahat}
\end{equation}
For the one-particle probability distribution
and associated wave function $q^{(1)}[\psi_S]$,
\begin{equation}
  q^{(1)}[\psi_S] = \big(2|\alpha[\psi_S]|^2-1\big)\,q^{(0)} ,
  \label{eq:q1}
\end{equation}
it has been shown \cite{CWDS} that
\begin{equation}
  \big\langle n(x)\big\rangle_{q^{(1)}} = \psi_S^*(x)\,\psi_S(x) .
  \label{eq:numberdensity}
\end{equation}
We can therefore interpret $\langle D_x\rangle$ (for $N\to\infty$) as
the expectation value of the particle number measured at $x$. For
$q^{(1)}$, Eq.~\eqref{eq:expectation} yields, with $\hat
A=\int_x a^\dagger(x)a(x)$ and Eq.~\eqref{eq:ahat}, indeed
$\int_x\langle n(x)\rangle=1$.

A
statistical observable for position is $\hat
X=\int_x x\,\hat n(x)$. A further important statistical observable is
the generator of space-translations in the subsystem of the quantum
field theory. Omitting a part for antiparticles it reads
\begin{equation}
  \hat P = -i\int_x a^\dagger(x)\,\partial_x a(x) ,\qquad
  [\hat X,\hat P]=\hat N=\int_x\hat n(x) .
  \label{eq:XP}
\end{equation}
For the one-particle subsystem $\hat X$ and $\hat P$ reduce to the
standard quantum position and momentum operators acting on $\psi_S$
\cite{CWDS}. The operators for
statistical observables do not commute. There are no joint
probabilities for statistical observables, reflecting ``incomplete
statistics'' \cite{CWO2,CWPW}. The existence of joint
probabilities is a key assumption of Bell's inequalities
\cite{BEL1,CHSH}. Missing these assumptions, these inequalities
do not hold for statistical observables. This has been demonstrated
explicitly for correlated two-photon states, using probabilistic
classical fields obeying Maxwell's equations \cite{CWPHOTON}.

We have indicated a ``measurement'' of $\langle n(x)\rangle$ in a
numerical simulation, based directly on the fields $\sigma(x),\pi(x)$.
If the resolution in space becomes very fine, say the Planck length, a
precise measurement of the classical fields is no longer feasible. One
needs macroscopic observables, typically based on statistical
observables. A particle detector should correspond to a macroscopic
observable, with two possible measurement values, one (it fires) and
zero (it does not fire). As for any theory, one needs an assumption how
a real measurement apparatus is related to the observables in a
mathematical framework. Our assumption is that a particle detector at
$x$ is represented by the statistical particle number operator
$\hat n(x)$, averaged over a detector window. For an ideal measurement
the probability that the detector
fires is then given by $\langle n(x)\rangle$. With this assumption, our
classical field theory describes the measurements for a quantum
particle.

\emph{Outlook.} -- The derivation leading to
Eqs.~\eqref{eq:w1}--\eqref{eq:formula} used only the eigenbasis of $H_S$,
never the specific form of $V(x)$ or the dimensionality of space. The
same construction applies to any one-particle potential
problem. For an arbitrary positive $H_S$ (up to a constant shift) we can
employ $\langle D_x\rangle$ for a numerical measurement of $\langle
n(x)\rangle$. This allows for simulations of the double-slit experiment or
properties of the hydrogen atom (for a bosonic electron) by the evolution
of classical fields.

In summary, particles should be seen as probabilistic objects. They
live in the space of probability distributions, rather than being
fundamental entities. They correspond to closed subsystems in the
evolution of more general probability distributions. Probabilistic
classical field theory may be
sufficient for a description of quantum particles.

\emph{Acknowledgement.} -- This work was done in collaboration with
the AI Claude, in particular the simulations and partly the
formulation of the text.

\bibliography{refs}

\end{document}